\documentclass[sigplan,nonacm]{acmart}
\setcopyright{none}
\acmDOI{}
\acmISBN{}
\hypersetup{keeppdfinfo}

\AddToHook{cmd/@mkauthors@iii/before}{}

\usepackage{amsmath}
\usepackage{xspace}
\usepackage{tikz}
\usetikzlibrary{arrows.meta}

\newcommand{\BB}[1]{BB#1\xspace}
\newcommand{\ploss}{p_{\mathrm{loss}}}
\newcommand{\ppauli}{p_{\mathrm{Pauli}}}

\begin{document}

\title[TimeLeap: Towards Real-Time Decoding of Atom Loss]{TimeLeap: Towards Real-Time Decoding of Atom Loss Using Revocable Belief Propagation}

\author{Ming Wang}
\affiliation{%
  \institution{North Carolina State University}
  \city{Raleigh}
  \state{NC}
  \country{USA}}
\email{mwang42@ncsu.edu}

\author{Frank Mueller}
\affiliation{%
  \institution{North Carolina State University}
  \city{Raleigh}
  \state{NC}
  \country{USA}}
\email{fmuelle@ncsu.edu}

\begin{abstract}
Atom loss in neutral-atom quantum computers introduces correlated errors. Loss is detected only at readout, potentially after a significant delay and without revealing when it occurred, complicating real-time quantum error correction. We present TimeLeap, a streaming belief-propagation
(BP) decoder that handles atom loss on a fixed decoding graph.
TimeLeap reuses messages across windows, stops when the commit region
is consistent, and can revise the most recently committed round.
On a 256-round bivariate bicycle (\BB{144})
memory circuit under depolarizing noise, TimeLeap with a four-round
window reduces failures by 34--52\% and edge updates by 95--98\%
relative to the best conventional sliding window. To handle atom loss, TimeLeap shares
error variables across candidate loss locations and enforces their
mutual exclusivity, reducing failures by 68\% on \BB{144} compared
with raw hyperedges. On an NVIDIA RTX~5090, TimeLeap sustains a 3\,ms
syndrome period on both \BB{72} and \BB{144}, with median end-to-end
latencies below 18\,ms. At a 1.25\,ms period on \BB{144}, committing
up to four queued rounds at once reduces P99 latency by 52\%
relative to single-round commits.
\end{abstract}


\maketitle

\section{Introduction}
\label{sec:intro}

Neutral-atom quantum processors provide the long-range, reconfigurable
connectivity required by high-rate quantum low-density parity-check
(qLDPC) codes such as bivariate bicycle (BB)
codes~\cite{bluvstein2024logical,bravyi2024bb,xu2024neutral}.
Atoms can be lost during Rydberg gates and optical-tweezer
transport~\cite{baranes2025loss,perrin2025ldu}. In repeated surface-code
experiments, Bluvstein et al.\ attributed roughly half of the errors
to atom loss~\cite{bluvstein2026fault}. We model loss as a
\emph{delayed erasure}~\cite{baranes2025loss,liu2026envelope}.
A loss-detection unit (LDU) identifies the missing atom at readout.
The decoder must account for the gates it could have missed and
the resulting correlated errors.

\begin{figure*}[t]
  \centering
  \resizebox{\textwidth}{!}{\begingroup
\definecolor{ink}{HTML}{172D45}
\definecolor{send}{HTML}{2159A1}
\definecolor{reply}{HTML}{007764}
\definecolor{muted}{HTML}{496175}
\definecolor{border}{HTML}{B8C9D7}
\definecolor{light}{HTML}{F1F6FA}
\definecolor{bpink}{HTML}{172D45}
\definecolor{bpfresh}{HTML}{285C9A}
\definecolor{bpkeep}{HTML}{006F63}
\definecolor{bpretry}{HTML}{9D4E16}
\definecolor{bpgray}{HTML}{576779}
\definecolor{bprule}{HTML}{BECCD7}
\normalsize
\begin{tikzpicture}[x=1cm,y=1cm,text=ink,font=\sffamily,
  frame/.style={draw=border,fill=light,rounded corners=3pt,line width=.6pt},
  flow/.style={line width=.9pt,-{Stealth[length=5pt,width=4pt]}},
  measure/.style={{Stealth[length=4pt]}-{Stealth[length=4pt]},line width=.65pt},
  note/.style={font=\sffamily\small,align=center,inner sep=1.2pt},
  title/.style={font=\sffamily\bfseries,inner sep=1.2pt},
  box/.style={rounded corners=2pt,draw=border,fill=white,line width=.55pt}]
  \begin{scope}[shift={(0,2.66)},x=1cm,y=.90cm,font=\small\sffamily,text=bpink,
  cell/.style={minimum width=7.6mm,minimum height=5.9mm,rounded corners=1.4pt,
               inner sep=0pt,line width=.55pt,font=\sffamily\bfseries\small},
  fresh/.style={cell,draw=bpfresh!65,fill=bpfresh!6,text=bpfresh},
  kept/.style={cell,draw=bpkeep,fill=bpkeep!12,text=bpkeep},
  past/.style={cell,draw=bpgray!60,fill=bpgray!13,text=bpgray},
  again/.style={cell,draw=bpretry,fill=bpretry!14,text=bpretry},
  labeltext/.style={align=left,anchor=west,inner sep=0pt},
  head/.style={font=\sffamily\bfseries\normalsize,inner sep=1pt},
  arrow/.style={line width=.85pt,-{Stealth[length=4pt,width=3.6pt]}}]
  \node[head,anchor=west,text=send] at (0,3.27) {(a) Decoder};
  \node[head] at (6.28,3.27) {Conventional sliding window};
  \node[head] at (14.62,3.27) {TimeLeap};
  \draw[bprule] (0,2.93)--(18.70,2.93);
  \draw[bprule] (10.40,3.50)--(10.40,-1.41);
  \node[labeltext] at (.03,2.27) {Round 4\\arrives};
  \node[labeltext] at (.03,.91) {Round 5\\arrives};
  \node[labeltext] at (.03,-.55) {Retiring\\checks};
  \draw[bprule] (0,.23)--(18.70,.23);
  \foreach \side/\origin in {1/2.61,2/10.96}{
    \begin{scope}[shift={(\origin,0)}]
      \foreach \i in {1,...,4}
        \node[fresh] at ({.91*(\i-1)},2.27) {$\i$};
      \ifnum\side=1 \def\spanwidth{3.10}\else \def\spanwidth{.37}\fi
      \foreach \x/\y in {0/2.70,.91/1.34}
        \draw[bpink,line width=1pt] (\x-.37,\y)--(\x+\spanwidth,\y);
      \node[past] at (0,.91) {$1$};
      \node[fresh] at (3.64,.91) {$5$};
      \foreach \i in {2,3,4}{
        \pgfmathsetmacro{\xx}{.91*(\i-1)}
        \ifnum\side=1
          \node[fresh] at (\xx,.91) {$\i$};
          \draw[bpgray!60,densely dotted] (\xx,1.93)--(\xx,1.43);
          \draw[bpgray,line width=.8pt] (\xx-.075,1.76)--(\xx+.075,1.61)
            (\xx-.075,1.61)--(\xx+.075,1.76);
        \else
          \node[kept] at (\xx,.91) {$\i$};
          \draw[arrow,bpkeep] (\xx,1.94)--(\xx,1.42);
        \fi
      }
      \fill[bpgray] (-.30,-.53) circle (1.25pt);
      \draw[arrow,bpkeep,rounded corners=2pt] (-.30,-.53) |- (.09,-.16);
      \draw[arrow,bpretry,rounded corners=2pt] (-.30,-.53) |- (.09,-.92);
      \node[labeltext,text=bpkeep] at (.17,-.16) {\textbf{Pass}};
      \node[labeltext,text=bpretry] at (.17,-.92) {\textbf{Fail}};
      \node[labeltext] at (1.13,-.16) {Commit round 2 and advance};
      \ifnum\side=1
        \node[labeltext] at (4.30,2.27) {Stop when all\\window checks pass};
        \node[labeltext,text=bpfresh] at (4.30,.91) {Reset messages\\for rounds 2--5};
        \node[past,minimum width=6.1mm,minimum height=5.2mm] at (1.44,-.92) {$1$};
        \node[labeltext,text=bpgray] at (1.99,-.92)
          {Round 1 stays committed. No retry.};
      \else
        \node[labeltext] at (4.30,2.27) {Stop when checks in\\the oldest round pass};
        \node[labeltext] at (4.30,.91)
          {\textcolor{bpkeep}{Inherit messages on 2--4}\\\textcolor{bpfresh}{Initialize round 5}};
        \node[again,minimum width=6.1mm,minimum height=5.2mm] at (1.44,-.92) {$1$};
        \foreach \i in {2,...,5}
          \node[fresh,minimum width=6.1mm,minimum height=5.2mm]
            at ({1.44+.73*(\i-1)},-.92) {$\i$};
        \draw[bpretry,line width=1pt] (1.14,-1.30)--(2.47,-1.30);
        \node[labeltext,text=bpretry] at (4.91,-.92)
          {Reopen round 1\\and retry once};
      \fi
    \end{scope}
  }
  \end{scope}
  \draw[border] (0,1.22)--(18.70,1.22);
  \node[title,anchor=west,text=send] at (0,.56) {(b) Service};
  \draw[frame] (2.21,.03) rectangle (5.53,1.04);
  \node[title] at (3.87,.75) {Client};
  \node[note] at (3.87,.34) {Track Pauli frame};
  \draw[flow,send] (5.53,.63)--(10.49,.63);
  \node[note,text=send] at (8.01,.914) {Syndrome and loss flags};
  \draw[flow,reply] (10.49,.055)--(5.53,.055);
  \node[note,text=reply] at (8.01,.328) {Correction for round $r$};
  \draw[frame] (10.50,.03) rectangle (18.70,1.04);
  \node[title] at (14.60,.75) {Decoding server};
  \node[note] at (14.60,.34) {Loss lookup $\to$ update priors and factors $\to$ TimeLeap};
  \fill[send!10] (.80,-.73) rectangle (8.35,-1.52);
  \fill[send!18] (8.35,-.73) rectangle (11.40,-1.52);
  \fill[bpretry!14] (11.40,-.73) rectangle (14.03,-1.52);
  \fill[reply!12] (14.03,-.73) rectangle (18.57,-1.52);
  \draw[ink,line width=.6pt] (.80,-.73)--(18.57,-.73);
  \foreach \x in {.80,5.00,14.03} \fill[send] (\x,-.73) circle (2pt);
  \node[note,text=send] at (.80,-.38) {Send $r$};
  \node[note,text=send] at (5.00,-.38) {Send $r+1$};
  \draw[measure,muted] (1.48,-.38)--node[note,fill=white]{Period $T$} (4.05,-.38);
  \node[note,text=muted] at (8.81,-.38) {$\cdots$};
  \node[note,text=send] at (13.55,-.38) {Send last input for $r$};
  \fill[reply] (18.57,-.73) circle (2.5pt);
  \node[note,text=reply,anchor=east] at (18.76,-.38) {Receive correction for $r$};
  \foreach \x in {8.35,11.40,14.03}
    \draw[white,line width=.8pt] (\x,-.78)--(\x,-1.52);
  \node[note] at (4.575,-1.125) {Buffer $B=W-1$ rounds \quad ($C=1$)};
  \node[note] at (9.875,-1.125) {Variable\\finalization};
  \node[note,text=bpretry] at (12.715,-1.125) {Reopen\\margin};
  \node[note,text=reply] at (16.30,-1.125) {Queue, decode and reply};
  \foreach \x in {.80,18.57} \draw[border,densely dashed] (\x,-1.52)--(\x,-2.56);
  \draw[border,densely dashed] (14.03,-1.52)--(14.03,-2.00);
  \draw[measure,send] (.80,-1.85)--node[note,text=send,fill=white]
    {Structural lag} (14.03,-1.85);
  \draw[measure,reply] (14.03,-1.85)--node[note,text=reply,fill=white]
    {Post-release latency} (18.57,-1.85);
  \draw[measure,ink] (.80,-2.39)--node[title,fill=white]
    {End-to-end latency for round $r$} (18.57,-2.39);
\end{tikzpicture}
\endgroup}
  \caption{TimeLeap decoding. (a) Bars mark checks for early stopping and green arrows show inherited messages.
    If a retiring check fails, TimeLeap reopens round 1. A successful retry from the priors commits rounds 1 and 2.
    (b) The server updates DEM templates by loss lookup. The reopen margin applies even without a retry. Times are schematic.}
  \Description{Conventional BP discards messages on overlapping
    rounds and keeps round 1 committed. TimeLeap retains the messages.
    Both decoders advance when all retiring checks pass. If any fail,
    only TimeLeap reopens round 1 and retries once from the priors.
    A timeline shows the buffer, variable finalization and reopen
    margin, followed by processing and delivery of the correction.}
  \label{fig:overview}
\end{figure*}
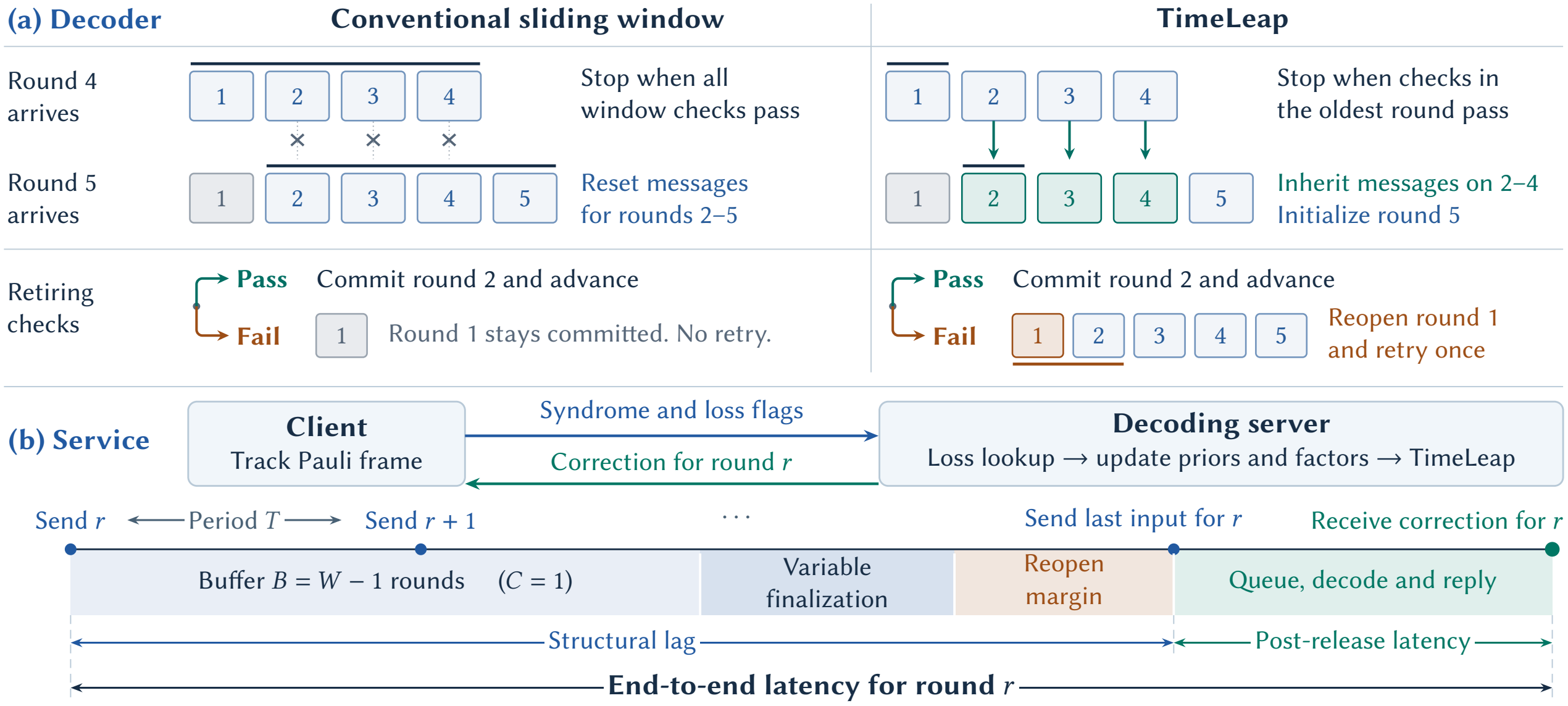

Decoding can stall a quantum program. In magic-state teleportation,
the controller needs a decoded measurement to choose the next
operation~\cite{litinski2019game}. Even a decoder that keeps pace with
syndrome extraction can delay that choice~\cite{viszlai2025swiper}.
This delay contributes to reaction time, which affects runtime and
resource requirements~\cite{khalid2025latency}.

The delay depends in part on how many future rounds the decoder
needs. A fault-tolerant program can span thousands of rounds, making
its detector error model (DEM) too large to decode as a single block.
A sliding window~\cite{iyengar2012windowed,skoric2023parallel,tan2023parallel,huang2023window,gong2024lowlatency}
processes $W$ rounds, commits the oldest $C$ rounds (the \emph{core}),
and retains $B=W-C$ rounds as a lookahead buffer. A shorter buffer
reduces the wait but makes decisions near the boundary less
reliable~\cite{mishima2026gap}. If commits are
irreversible~\cite{gong2024lowlatency,kinetics2026window}, a bad
decision can propagate into later windows.

To limit error propagation, we introduce \emph{TimeLeap}, a streaming
belief-propagation (BP) decoder that can revise its most recently
committed round. TimeLeap normally advances one round at a time and
reuses messages on overlapping rounds. If a check would retire
unsatisfied, the decoder reopens the last committed round
(Figure~\ref{fig:overview}(a)).

The \emph{syndrome period} $T$ separates consecutive rounds
(Figure~\ref{fig:overview}(b)). Bluvstein et al.~\cite{bluvstein2026fault}
report $T=4.45$\,ms for a neutral-atom surface code.
We measure \emph{end-to-end latency} from
sending round $r$ to receiving its correction. The \emph{structural
lag} ends when the client sends the last required input. It includes
the buffer, the wait for variables affecting later checks to freeze
(\emph{variable finalization}), and one round to revise the commit
(\emph{reopen margin}). The remaining \emph{post-release latency}
covers queueing, decoding, and communication.

At fixed $B$, a smaller core shortens the window $W=B+C$.
On average, a core round waits for $(C-1)/2$ later core rounds
in addition to the $B$ buffer rounds. Setting $C=1$ eliminates
this extra structural
lag, but each shift then retains $B$ rounds and adds only one.
Restarting BP would recompute messages on all $B$ retained rounds.
If this pushes the mean processing time above $T$, a growing queue
can more than offset the reduction in structural lag and increase
end-to-end latency~\cite{skoric2023parallel}.
We make four contributions.

\textbf{Streaming BP for one-round commits.} With $C=1$,
stopping BP as soon as the oldest round is consistent reduces
failures by 34--54\% and edge updates by 85--87\% at $W=4$.
Inheriting messages across windows, as in classical LDPC
pipelines~\cite{feltstrom1999ldpccc,iyengar2012windowed}, saves
another 24--30\% of edge updates with little change in logical
error rate (LER).

\textbf{Revocable commits (reopen).} If a check would leave the
window unsatisfied, TimeLeap reopens the last committed round and
retries BP once from the priors with a new layer order.
At $W=4$, reopening reduces failures
by 33--55\% and increases edge updates by 2--20\%.

\textbf{Online loss-aware DEM compilation.} By enumerating
candidate loss locations offline, TimeLeap updates local priors and
activates loss-aware factor nodes online as loss readouts arrive,
without rebuilding the base graph (simplified offline with
GARI~\cite{gari2025}). We compare four loss compilations under BP and
show that pairing a shared minimum basis with one multi-state
\emph{location node} per lost atom reduces failures by 68\% on
\BB{144} and 25\% on \BB{72} at $\ploss=0.003$, with roughly half
the edge updates of raw hyperedges~\cite{baranes2025loss}.

\textbf{Real-time GPU streaming engine.} Our C++/CUDA engine
shares commits across ensemble members and overlaps host preparation
with GPU execution. On an NVIDIA RTX~5090, it sustains a syndrome
period of $T=3$\,ms at $\ploss=0.003$. Median end-to-end latency
is 16.6\,ms on \BB{72} and 17.4\,ms on \BB{144}, including a nominal
15\,ms structural lag (Figure~\ref{fig:overview}(b)). When syndrome
rounds accumulate in the queue,
the engine can commit up to four rounds in one BP solve while retaining
three rounds of lookahead. At $T=1.25$\,ms, this reduces P99 latency
on \BB{144} from 88.6 to 42.5\,ms (52\%).

\section{Modeling Delayed Erasures}
\label{sec:model}

An immediate erasure flag identifies the faulty operation.
A flag delayed until readout identifies the lost atom but leaves
the time of loss unknown.

In our circuit, each syndrome-extraction (SE) round ends with a
teleportation-based loss-detection unit (LDU)~\cite{perrin2025ldu}.
As Figure~\ref{fig:tldu} shows, the LDU transfers the data to a fresh
block and measures the old block. We number an atom's possible loss
locations in chronological order, using $\tau=1,\ldots,N$ to index
the individual gate and transport opportunities between initialization
and readout. A loss flag is consistent with any of these locations.

\begin{figure}[t]
  \centering
  \resizebox{\columnwidth}{!}{
\begin{tikzpicture}[x=1cm,y=1cm,font=\small,
    edge/.style={draw=black!44,line width=.42pt},
    heading/.style={font=\small\bfseries},
    annotation/.style={font=\footnotesize},
    cxlink/.style={->,draw=teal!65!black,line width=.52pt},
    hole/.style={draw=red!72!black,fill=white,line width=.95pt},
    flag/.style={font=\scriptsize\bfseries,text=red!72!black,inner sep=0pt}]
  \def\plane#1#2{%
    \begin{scope}[shift={(0,#1)},x={(.71cm,-.095cm)},y={(.23cm,.32cm)}]
      \filldraw[edge,fill=#2] (-.42,-.46) -- (2.42,-.46) -- (2.42,2.46) -- (-.42,2.46) -- cycle;
      \foreach \n in {0,1,2}{
        \draw[black!15,line width=.35pt] (\n,-.41) -- (\n,2.41)
          (-.37,\n) -- (2.37,\n);
      }
    \end{scope}}
  \foreach \stage/\offset/\titletext in
      {1/0/{Loss accumulates},2/3.22/{Transversal CX},3/6.44/{$X$ readout}}{
    \begin{scope}[shift={(\offset,0)}]
      \node[heading] at (.95,1.49) {\titletext};
      \ifnum\stage>1
        \plane{-1.92}{teal!7}
        \foreach \i in {0,1,2}{\foreach \j in {0,1,2}{
          \coordinate (lower) at (.71*\i+.23*\j,-1.92-.095*\i+.32*\j);
          \filldraw[draw=teal!65!black,fill=teal!45] (lower) circle (3pt);
        }}
      \fi
      \ifnum\stage=2
        \foreach \i in {0,1,2}{\foreach \j in {0,1,2}{
          \pgfmathtruncatemacro{\emptyflag}{(\i==1 && \j==0)||(\i==2 && \j==2)}
          \ifnum\emptyflag=0
            \draw[cxlink] (.71*\i+.23*\j,-.095*\i+.32*\j)
              -- (.71*\i+.23*\j,-1.92-.095*\i+.32*\j+.12);
          \fi
        }}
      \fi
      \plane{0}{blue!6}
      \foreach \i in {0,1,2}{\foreach \j in {0,1,2}{
        \coordinate (site) at (.71*\i+.23*\j,-.095*\i+.32*\j);
        \pgfmathtruncatemacro{\emptyflag}{(\i==1 && \j==0)||(\stage>1 && \i==2 && \j==2)}
        \ifnum\emptyflag=1
          \draw[hole] (site) circle (4.35pt);
          \ifnum\stage=3 \node[flag] at (site) {!};\fi
        \else
          \ifnum\stage=3
            \filldraw[draw=blue!50!black,fill=white] (site) circle (3.7pt);
            \ifnum\i=2 \ifnum\j=0
              \node[font=\tiny,inner sep=0pt] at (site) {$-$};
            \else \node[font=\tiny,inner sep=0pt] at (site) {$+$};\fi
            \else \node[font=\tiny,inner sep=0pt] at (site) {$+$};\fi
          \else \filldraw[draw=blue!55!black,fill=blue!38] (site) circle (3pt);\fi
        \fi
      }}
      \ifnum\stage=1
        \node[annotation] at (.98,-.62) {Old data block};
        \draw[hole] (.10,-1.46) circle (4.35pt);
        \node[anchor=west,annotation] at (.28,-1.46) {empty site};
        \draw[hole] (.10,-1.96) circle (4.35pt);
        \node[flag] at (.10,-1.96) {!};
        \node[anchor=west,annotation] at (.28,-1.96) {loss flag};
      \fi
      \ifnum\stage=2
        \node[annotation] at (.95,-2.55) {Fresh block in $\lvert0\rangle^{\otimes n}$};
      \fi
      \ifnum\stage=3
        \node[annotation] at (.97,1.03) {then discard old block};
        \node[annotation] at (.95,-2.55) {Keep new block};
      \fi
    \end{scope}
  }
  \foreach \x in {2.52,5.74}{\draw[->,black!65] (\x,.20) -- (\x+.34,.20);}
  \draw[->,rounded corners=4pt,black!75,line width=.65pt]
    (7.40,-2.78) -- (7.40,-3.26) -- (-.65,-3.26) -- (-.65,-.08)
    -- (-.36,-.08);
  \node[fill=white,inner xsep=5pt,annotation] at (3.36,-3.26) {Repeat next round};
\end{tikzpicture}}
  \caption{Teleportation LDU. Red circles mark empty sites
    and exclamation marks flag losses. Each CX requires both
    atoms. A negative $X$ outcome adds a $Z$ correction to the
    fresh block's Pauli frame.}
  \Description{The old block loses atoms at two sites before readout.
    Each surviving atom controls a CX onto a fresh atom below it.
    The old block is measured and discarded, and the fresh block
    becomes the data block for the next round.}
  \label{fig:tldu}
\end{figure}
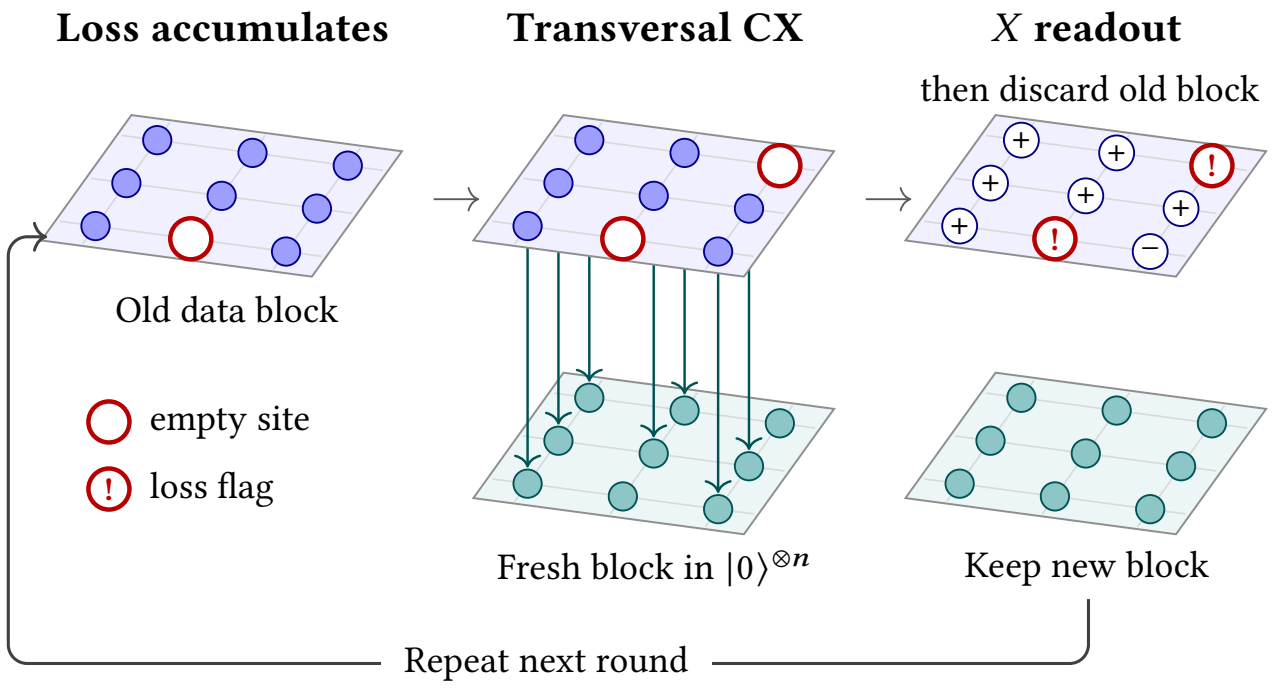

\begin{figure*}[t]
  \centering
  \resizebox{\textwidth}{!}{
\begingroup
\definecolor{lossedge}{HTML}{865021}
\definecolor{lossblue}{HTML}{225583}
\definecolor{lossgreen}{HTML}{00695D}
\begin{tikzpicture}[x=1cm,y=1cm,font=\small,
  wire/.style={line width=.55pt},
  meter/.style={draw,fill=white,inner sep=1.7pt,font=\footnotesize},
  changed/.style={draw=lossgreen,fill=lossgreen!11,line width=.7pt},
  check/.style={draw=black!75,fill=white,rectangle,minimum size=4.2mm,
    inner sep=0pt,font=\footnotesize},
  heading/.style={font=\small\bfseries,align=center},
  detail/.style={font=\footnotesize,align=center}]
  \begin{scope}[x=.86cm,y=.65cm]
  \def\cx#1#2#3{%
    \draw[wire] (#1,#2) -- (#1,#3);
    \fill (#1,#2) circle (2pt);
    \draw[wire,fill=white] (#1,#3) circle (3pt);
    \draw[wire] ([xshift=-3pt]#1,#3) -- ([xshift=3pt]#1,#3)
                ([yshift=-3pt]#1,#3) -- ([yshift=3pt]#1,#3);}
  \def\skipped#1#2{%
    \draw[gray,densely dashed] (#1,-1.30) -- (#1,#2);
    \draw[gray,fill=white] (#1,-1.30) circle (1.6pt);
    \draw[gray,fill=white] (#1,#2) circle (3pt);
    \draw[gray] ([xshift=-3pt]#1,#2) -- ([xshift=3pt]#1,#2)
                ([yshift=-3pt]#1,#2) -- ([yshift=3pt]#1,#2);}
  \foreach \panel/\base/\loss in {1/0/.62,2/-3.40/2.68}{
    \begin{scope}[shift={(0,\base)}]
      \foreach \y/\labeltext in {0/{$q_1$},-.65/{$a_1$},-1.30/{$q_2$},-1.95/{$a_2$},-2.60/{$q_3$}}
        \node[anchor=east] at (-.10,\y) {\labeltext};
      \foreach \y in {0,-2.60} \draw[wire] (0,\y) -- (9.26,\y);
      \draw[wire] (0,-1.30) -- (\loss,-1.30);
      \draw[gray,densely dashed] (\loss,-1.30) -- (9.26,-1.30);
      \draw[red!65!black,line width=1.2pt]
        (\loss-.07,-1.39) -- (\loss+.07,-1.21)
        (\loss-.07,-1.21) -- (\loss+.07,-1.39);
      \node[anchor=east,text=red!65!black,fill=white,inner sep=.5pt] at (\loss-.11,-1.30) {$\tau_{\panel}$};
      \foreach \r/\offset in {1/0,2/4.75}{
        \begin{scope}[shift={(\offset,0)}]
          \ifnum\panel=1 \node[heading] at (2.23,.785) {Round \r};
          \draw[black!45] (.03,.377) -- (4.52,.377);\fi
          \foreach \start/\finish/\y in {.04/2.17/-.65,2.18/4.17/-1.95}{
            \node[anchor=west,inner sep=0pt] at (\start,\y) {$\lvert0\rangle$};
            \draw[wire] (\start+.39,\y) -- (\finish,\y);
          }
          \cx{.82}{0}{-.65}
          \cx{3.48}{-2.60}{-1.95}
          \ifnum\panel=2 \ifnum\r=1 \cx{1.48}{-1.30}{-.65}\else \skipped{1.48}{-.65}\fi
          \else \skipped{1.48}{-.65}\fi
          \skipped{2.96}{-1.95}
          \ifnum\panel=\r
            \node[meter,changed] (m) at (2.24,-.65) {0 or 1};
            \node[check,anchor=west] (det) at ([xshift=3pt]m.east) {\ifnum\r=1 $1$\else $3$\fi};
            \draw[wire] (m.east)--(det.west);
          \else
            \ifnum\r=1 \node[meter] at (2.24,-.65) {read 0};
            \else \node[meter] at (2.24,-.65) {repeat};\fi
          \fi
          \ifnum\r=1
            \node[meter,changed] (m) at (4.17,-1.95) {0 or 1};
            \node[check,anchor=west] (det) at ([xshift=3pt]m.east) {$2$};
            \draw[wire] (m.east)--(det.west);
          \else \node[meter] at (4.17,-1.95) {repeat};\fi
        \end{scope}
      }
    \end{scope}
  }
  \end{scope}
  \begin{scope}[font=\footnotesize,inner sep=0pt]
    \draw[black!50] (-.54,-4.20)--(8.08,-4.20);
    \foreach \x/\txt in {-.04/Time,1.60/Prior given flag,3.20/Bit,4.57/Detectors,6.83/Joint probability}
      \node at (\x,-4.46) {\txt};
    \draw[black!40] (-.54,-4.70)--(8.08,-4.70);
    \foreach \i/\pair/\base in {1/12/-5.13,2/23/-6.00}{
      \node at (-.04,\base) {$\tau_{\i}$};
      \node at (1.60,\base) {$\pi_{\i}$};
      \foreach \bit/\dy in {0/.205,1/-.205}{
        \ifnum\bit=0 \def\rowink{black}\else \def\rowink{lossgreen}\fi
        \node[text=\rowink] at (3.20,\base+\dy) {$\bit$};
        \node[text=\rowink] at (4.57,\base+\dy) {$\ifnum\bit=0\emptyset\else\pair\fi$};
        \node[text=\rowink] at (6.83,\base+\dy) {$\pi_{\i}\times 1/2=\pi_{\i}/2$};
      }
    }
    \draw[black!20] (-.54,-5.565)--(8.08,-5.565);
    \draw[black!50] (-.54,-6.45)--(8.08,-6.45);
  \end{scope}
  \draw[black!25] (8.33,.74)--(8.33,-6.45);
  \begin{scope}[shift={(10.18,0)}]
    \input{figs/loss-graph-compilations}
  \end{scope}
\end{tikzpicture}
\endgroup}
  \caption{Loss of $q_2$ in a repetition code. Dashes mark the empty site and skipped CXs. Given a flag, loss at $\tau_i$
    has probability $\pi_i$ ($\pi_1+\pi_2=1$). With no other faults, shaded readouts share one uniformly random bit,
    giving each row probability $\pi_i/2$. Here Baranes and the shared minimum basis both allow $12\oplus23=13$,
    canceling detector 2. Location and pattern nodes exclude $13$.}
  \Description{The ancillas measure Z1 Z2 and Z2 Z3 in each round.
    Detectors 1 and 2 correspond to the two first-round checks and
    detector 3 to the first check in round two. At each loss time,
    bit zero gives no flip. Bit one flips pair 12 for the first loss
    time or pair 23 for the second. Averaging independently
    assigns pair 13 probability pi one times pi two over four.
    The location and pattern nodes both give it zero probability.}
  \label{fig:repetition-loss}
\end{figure*}

To enumerate these locations, we assign a loss probability $\ploss$
to each gate or transport opportunity. Either participant in a
Rydberg CX can be lost just before the gate. Transport by
acousto-optic deflectors (AODs) introduces additional opportunities.
During SE, the data atoms stay in place while the ancillas move
before each CX and before readout. During teleportation, a fresh data
atom can be lost in transit before its LDU CX and an old data atom
before its LDU readout. We assume that atoms loaded by the final LDU
survive. Bluvstein et al.~\cite{bluvstein2026fault} also transport
ancillas between zones. We model these loss opportunities without
specifying array geometry or AOD trajectories.

A loss between operations has the same circuit effect as a loss
immediately before the next operation. From $\tau$ until readout,
the site remains empty and each subsequent CX involving it leaves
the partner idle~\cite{baranes2025loss,liu2026envelope}. We record
a missing readout as 0. An atom lost before its first SE gate can
therefore miss several CXs, whereas one lost just before LDU readout
misses none. The skipped gates determine which stabilizer cancellations
break and, hence, which detectors and logical observables can flip
together. The decoder models this dependence on $\tau$ alongside
ordinary Pauli errors.

\section{Compiling Loss into a Fixed Graph}
\label{sec:compile}

\subsection{Generalizing DEM with Loss}
Consider a three-qubit repetition code prepared in
$\lvert +_L\rangle=(\lvert000\rangle+\lvert111\rangle)/\sqrt{2}$.
In each of two rounds (shown without an intermediate LDU for clarity),
fresh ancillas $a_1$ and $a_2$ measure $Z_1Z_2$ and $Z_2Z_3$ in that
order. Suppose qubit~2 is lost in round~1 and remains absent through
round~2. The product of the two
checks, $(Z_1Z_2)(Z_2Z_3)=Z_1Z_3$, is a stabilizer supported entirely
by the surviving qubits. Its eigenvalue remains $+1$, so their $Z$
readouts agree. For the chosen $\lvert+_L\rangle$ state, tracing out
qubit~2 leaves an equal mixture of $00$ and $11$. Each subsequent
check skips its CX from qubit~2 and reads the same uniformly random bit.

A detector fires when its parity changes from the previous round,
starting from even parity. In Figure~\ref{fig:repetition-loss}, a
loss before the first check exposes the shared bit to both checks in
round~1. A loss between the checks exposes it to the second check in
round~1 and to the first check in round~2. Given the loss time, the
corresponding pair fires with probability $1/2$. Otherwise no detector
fires.

At each of the $N$ opportunities in Section~\ref{sec:model}, a
surviving atom is lost with probability $\ploss$. Given a loss
flag, the prior for opportunity $\tau$ is
\[
  \pi_\tau = \frac{(1-\ploss)^{\tau-1}\ploss}{1-(1-\ploss)^N}.
\]
When several opportunities produce the same deleted-gate circuit,
we add their probabilities and compile that circuit once.
With the loss fixed at $\tau$ and other faults absent, the pattern of
detector and logical flips is uniform on a binary space $G_\tau$.
We call the basis vectors of $G_\tau$ \emph{gauges}. Each gauge is
selected independently with probability $1/2$. The XOR of the
selected gauges gives the flip pattern.

With several flagged atoms, direct enumeration requires a circuit
for each combination of loss times. Baranes et al.~\cite{baranes2025loss}
delete gates for one loss at a time and average the resulting hyperedge
probabilities over $\tau$. Using these marginals independently allows
gauges from mutually exclusive times to fire together. Liu et
al.~\cite{liu2026envelope} select one Pauli-envelope pattern per
flagged atom. At fixed loss times, the XOR of these envelopes covers
the joint loss effects and can include extra patterns.

We enumerated all single losses in three rounds of \BB{72} and
\BB{144}, with a teleportation LDU in each round. The deleted-gate
gauges and the Pauli envelope spanned the same $G_\tau$ at all
3,384 and 6,768 locations, respectively. Their XOR spaces thus agree
for any fixed choice of these locations.
We therefore use the deleted-gate circuits to generate the spaces
that we compile into the decoding graph below.

\subsection{Encoding loss on the decoding graph}
\label{sec:loss-graphs}

We precompute the loss spaces $G_\tau$ and probabilities $\pi_\tau$
offline. Each loss flag tells the decoder which atom's priors or nodes
to activate. Figure~\ref{fig:repetition-loss} illustrates the four
methods evaluated in Section~\ref{sec:res-compile}. The first two
share a panel because their graphs coincide in this example.

\paragraph{Baranes (raw hyperedges).}
For each $\tau$, we use the gauge hyperedges reported by
Stim~\cite{gidney2021stim} for the circuit with skipped gates as our
basis $B_\tau$. Following Baranes
et al.~\cite{baranes2025loss}, we assign each variable $v$ a loss
contribution of $\tfrac12\sum_{\tau:\,v\in B_\tau}\pi_\tau$.
BP treats these contributions as independent.
Consider only the two loss times in Figure~\ref{fig:repetition-loss},
so $\pi_1+\pi_2=1$. At $\tau_1$ the only gauge is $12$ and at
$\tau_2$ it is $23$. After averaging, these two gauges fire
independently with probabilities $\pi_1/2$
and $\pi_2/2$. Together they produce $12\oplus23=13$ with probability
$\pi_1\pi_2/4$, although neither loss time can produce $13$.

\paragraph{Shared minimum basis.}
We keep the averaging rule and pool minimum-weight bases for all
loss times of one atom. A vector's weight is the number of detectors
it flips. We select the missing-readout vector first, then rank
candidates by decreasing $\sum_{\tau:\,v\in G_\tau}\pi_\tau$, favoring
lighter vectors in ties. We add $v$ to each $B_\tau$ for which
$v\in G_\tau$ and $v$ is independent of the vectors already chosen.
This can increase the weight of an individual basis.

The one-dimensional spaces in Figure~\ref{fig:repetition-loss} leave
no choice of basis. Consider instead two loss times with
$B_1=\{13,23\}$ and $B_2=\{12\}$. Since $13\oplus23=12$, changing
$B_1$ to $\{12,13\}$ preserves its span and weight ($2+2=4$).
Both times now use $12$, so the loss flag updates just two variables
($12,13$) instead of three ($12,13,23$). The loss contribution to
$12$ rises from $\pi_2/2$ to $(\pi_1+\pi_2)/2=1/2$, while $23$
retains its ordinary Pauli prior. The pattern $23$ remains possible
at the first loss time through $12\oplus13$. Sharing reduces the
number of priors we update without changing either loss-time prior.

For all three codes, each selected vector matches an existing
Pauli DEM column. A loss flag therefore changes only the priors
of existing variables.

\paragraph{Shared minimum basis + location nodes.}
We add one node per flagged atom. Its states are the candidate
loss times, with priors $\pi_\tau$.
A state $\tau$ enables loss flips only on $B_\tau$. In
Figure~\ref{fig:repetition-loss}, the node enables either $12$ or
$23$, so the two gauges cannot fire together.
During BP the node uses incoming beliefs to update the relative
weights of the candidate times and sends revised flip probabilities
back to the shared variables. Those variables already connect to
the detector checks.

\paragraph{Pattern nodes.}
Here the state of a flagged atom is an entire flip pattern $j$.
We sum over all loss times that can generate it, giving it prior
$\sum_{\tau:\,j\in G_\tau}\pi_\tau 2^{-\dim G_\tau}$.
In Figure~\ref{fig:repetition-loss}, both times contribute to the
empty pattern. The three states $\emptyset$, $12$, and $23$ have
priors $1/2$, $\pi_1/2$, and $\pi_2/2$, respectively.
The node connects directly to the affected detectors, alongside the
ordinary Pauli variables. This is the factor-graph counterpart of
Envelope-MLE~\cite{liu2026envelope}. Both node types encode the same
distribution for one atom. Across 300 random atoms, summing over all
basis assignments at each loss time reproduced the location node's
update to within $8\times10^{-16}$.

All four compilations use the same GARI graph~\cite{gari2025}.
Within each sector, GARI uses an auxiliary
parity variable to group faults with the same detector support. On the
12-round \BB{144} circuit, this reduces the edge count from 482{,}112
to 214{,}272 and the maximum check degree from 278 to 41. Without
loss, all four compilations reduce to the same Pauli graph.

\section{Streaming Belief Propagation with Revocable Commits}
\label{sec:stream}

\subsection{Window schedule, stopping, and inheritance}

As each round arrives, TimeLeap updates the graph from the loss flags
and decides which corrections it can commit.
Figure~\ref{fig:overview}(a) illustrates the schedule for a one-round
core. When round $r$ arrives, we activate its checks and run layered
min-sum BP on rounds $r-W+1,\ldots,r$. One BP iteration processes
each active check layer once. We use the adaptive scaling factor
$\alpha_t=1-2^{-t}$~\cite{roffe2020landscape}. The iteration index
$t$ starts at 1 for each new window and resets to 1 on a retry.

When BP stops, we propose a commit for the oldest $C$ rounds. A commit
freezes each variable at its hard decision when its last check reaches the commit boundary
and folds its value into the remaining checks. After final readout,
all remaining checks must pass. By default, we allow up to 100 BP
iterations per attempt in intermediate windows and 500 at the final
stage. The short-block ensemble and the real-time experiments in
Figure~\ref{fig:latency} use 100 at both stages.

\paragraph{Commit-region stopping rule.} A conventional decoder
requires every check in the window to pass. Checks at the leading
edge may still lack future syndromes. As BP tries to satisfy these
checks, oscillations in the buffer can spread back into an already
consistent core. Each TimeLeap member stops as soon as all checks in
the core pass, leaving the $B=W-C$ buffer rounds unconstrained. On
\BB{144} at $W=4$ and $p=0.002$, 86\% of windows need just one
iteration, with a mean of 1.26 iterations per window.

\paragraph{Message inheritance.} The next syndrome round lets BP
revisit unsatisfied buffer checks. TimeLeap keeps the check-to-variable
messages and variable posteriors on the $B$ overlapping rounds.
Only new variables start from their priors. Earlier decoders pass
updated syndromes~\cite{kuo2024streaming} or carry uncommitted
detectors into the next window~\cite{maurer2025fpga}. Reusing the
internal BP state lets TimeLeap work within one window, avoiding the
wait for multiple time blocks in parallel window
decoding~\cite{skoric2023parallel,tan2023parallel}.

\subsection{Revocable commits}
\label{sec:reopen}
A check \emph{retires} when a commit fixes its last free variable.
A commit that leaves a retiring check unsatisfied is \emph{invalid}
because no later decision can repair it.

On an invalid proposal, TimeLeap \emph{reopens} the last committed
round. It unfreezes that round, restores the original priors and
candidate loss times in the enlarged window, clears the messages,
and reruns BP with a new random layer order. A successful retry
commits the reopened round together with the current core. Keeping
earlier rounds fixed bounds the delay but rules out corrections
that require revising them. We allow one retry per commit and one
at final readout. If a retry fails, we report the shot as unsolved.

We track corrections in a software Pauli frame~\cite{chamberland2018frame}.
Reopening can revise the frame until a logical measurement or a
non-Clifford operation consumes it.
Sriram et al.~\cite{kinetics2026window} perform commits irreversibly. Classical
SC-LDPC error-propagation mitigations (window expansion, adaptive
shifts, and variable-node doping)~\cite{zhu2020propagation,klaiber2018adaptive}
do not undo committed bits. Chen et al.~\cite{qecstack2026} propose
running two decoders in parallel and revising the faster result if
the more accurate decoder finishes before the feed-forward deadline.
Section~\ref{sec:res-stream} examines how many prior rounds TimeLeap
needs to reopen.

\section{Real-Time GPU Streaming Engine}
\label{sec:gpu-engine}

\subsection{Shared commits for long-circuit ensembles}
\label{sec:shared-commit}
BP can oscillate on degenerate codes with short
cycles~\cite{roffe2020landscape,muller2025relaybp}. To improve
convergence, we run $M$ parallel BP members with disordered
memory~\cite{muller2025relaybp}. Each member independently reshuffles
the check layers before each iteration.

At the start of each shot, member $m$ independently draws a memory
coefficient $\gamma_{m,v}$ for each variable $v$ from the uniform
distribution $\mathcal U(a,b)$ on $[a,b]$. The coefficient stays
fixed across iterations, window shifts, and retries. For the next
iteration, we weight the original prior log-likelihood ratio (LLR)
by $1-\gamma_{m,v}$ and the clipped posterior LLR by $\gamma_{m,v}$.
We draw the random weights uniformly from
$\mathcal U(0,0.4)$ for the surface code,
$\mathcal U(-0.2,0.2)$ for \BB{72}, and $\mathcal U(0,0.05)$ for
\BB{144} (Section~\ref{sec:mle}).

In the short-block comparison ($R=12$ rounds, $M=12$ members), members decode
independently and we select the lowest-weight valid solution at
termination. For real-time decoding, we use \emph{shared commits}.
At each window, all $M$ members solve in parallel. We discard invalid
proposals and score each remaining candidate by summing the marginal
prior LLRs of its active flipped physical variables and adding $7$ per
unsatisfied check in the window. The lowest score wins, with ties broken by
member index. All members adopt the winner's decisions for the
variables being committed. Members that already agree on these
variables keep their in-window messages. The others clear them.
If no member proposes a valid commit, the ensemble jointly reopens
the last committed round and retries once.

\paragraph{Variable finalization and release.}
A measurement error in round $r$ can flip detectors in both $r$ and
$r+1$. BP can still update this variable while the second detector
lies in the buffer. With $C=1$, it freezes one step after $r$ reaches
the commit boundary. Figure~\ref{fig:overview}(b) shows this extra
wait as variable finalization, separate from the reopen margin.
The server releases a correction for $r$ once all variables introduced
in $r$ are frozen and none can be reopened.

\subsection{C++/CUDA streaming architecture}
\label{sec:gpu-arch}
Our C++/CUDA engine runs shared-commit BP on \BB{72} and \BB{144}.
Because shared commits reduce solution diversity across members
compared with independent decoding, we expand the real-time ensemble
for Figure~\ref{fig:latency} to 16 members with single-precision BP
messages and allow up to 100 iterations per attempt, including the
single retry and the final readout. Four components divide the work
between the host and the GPU.

\textbf{Incremental graph updates.} Each round, the host appends
the new SE gadget from a precomputed template and applies the loss
flags. First-fit coloring assigns checks incrementally to 19 parallel
layers on both codes. A median four-round window has 3{,}780 checks
and 42{,}588 edges on \BB{72}, and 7{,}560 checks and 85{,}176 edges
on \BB{144}.

\textbf{Resident window templates.} Interior windows reuse cached CSR
topologies and GARI projections by index translation. The GPU updates
location nodes and scores shared commits without transferring data
to the host between BP iterations.

\textbf{Cooperative CUDA Graphs.} Each member runs a cooperative
kernel with 16 lanes per check. On the RTX~5090, each member uses
one cluster of eight blocks with 512 threads per block on both codes.
A single CUDA Graph captures layer-order generation, all member solves,
and shared-commit selection. We update the graph at each window with
\texttt{cuGraphExecUpdate}.

\textbf{Speculative host preparation.} Because the set of
  retiring variables and checks in an ordinary window does not depend on
  hard decisions, the host speculatively applies the cut for round $r$,
  appends round $r+1$, and stages its descriptors into a second buffer
  while the GPU solves round $r$. On a joint reopen, the host rolls back
  its log and retries.

\begin{figure*}[t]
  \centering
  \includegraphics[width=\textwidth]{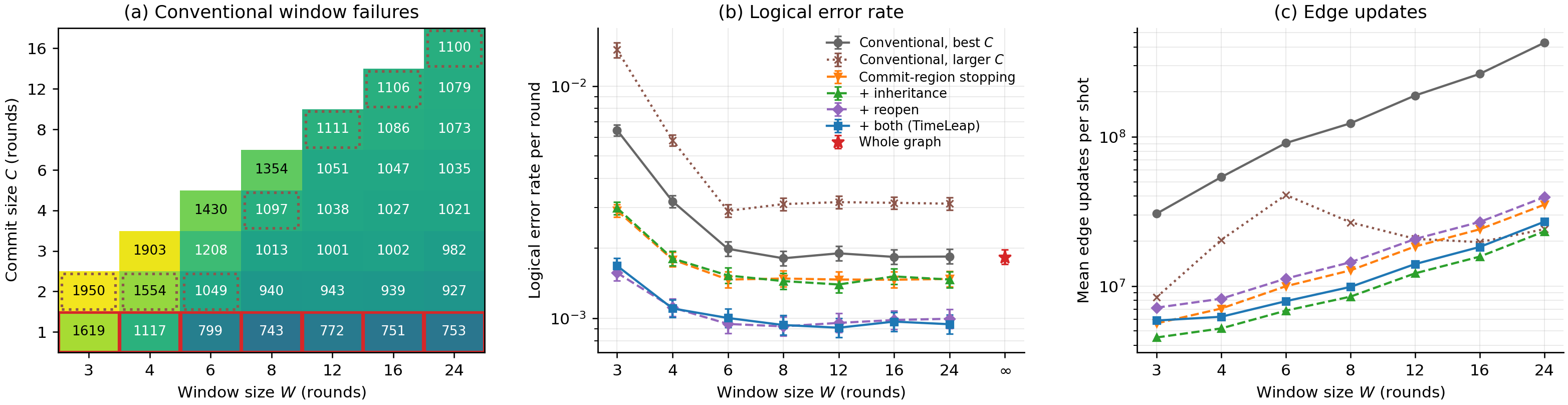}
  \caption{\BB{144} $Z$ memory over 256 rounds ($p=0.003$, 2{,}000 shots). (a) At each $W$, red boxes mark the best conventional
  core ($C=1$) and dotted boxes the largest $C$ with at most 50\% more failures. (b) Per-round LER with 95\% Wilson intervals.
  The star marks cold-start whole-graph BP. (c) Mean edge updates per shot.}
  \Description{At each window size, committing one round minimizes
  conventional decoding failures. TimeLeap's error rate begins to
  level off at four rounds. It uses fewer edge updates than the
  conventional decoder.}
  \label{fig:e1}
\end{figure*}

\paragraph{Adapting the core size to the queue.}
\emph{Fixed} TimeLeap uses a $C=1, W=4$ (buffer $B=W-C=3$) window
configuration to keep structural lag small. Under backlog, however,
it is beneficial to allow a larger core size to temporarily increase
throughput. \emph{Adaptive} TimeLeap expands the core to process up
to four already queued rounds in one window without waiting to fill a
batch, while keeping $B=3$ ($1\leq C\leq4$, $W=C+3$).

With $C=1$, the nominal structural lag is $5T$ in our circuits
(three buffer rounds, one for variable finalization, and one for
reopening). At $C=4$, it can reach $8T$ for the oldest round whose
release waits on that four-round commit. Adaptive incurs this extra
lag only when the additional inputs have already arrived. Advancing
several rounds in one solve reduces repeated work on overlapping
windows and can raise throughput enough to drain the queue.

\section{Evaluation}
\label{sec:results}

We isolate the streaming mechanisms under Pauli noise
(Section~\ref{sec:res-stream})
and test four loss compilations (Section~\ref{sec:res-compile}).
We compare the ensemble with maximum-likelihood decoding
(MLE) using Gurobi~\cite{gurobi2026}
(Section~\ref{sec:mle}), then measure long-circuit accuracy and
latency (Section~\ref{sec:res-latency}).

Paired comparisons use the same shots and a two-sided binomial
test on discordant outcomes.

A shot fails if the decoder finds no correction consistent with the
syndrome (\emph{unsolved}) or leaves a logical error (\emph{logical}).
The per-round LER is $1-(1-P_R)^{1/R}$, where $P_R$ is the probability
of either failure over $R$ rounds.

\subsection{Streaming mechanisms}
\label{sec:res-stream}

To isolate window size from loss modeling, we use the \BB{144}
$Z$-memory circuit of Gong et al.~\cite{gong2024lowlatency} with
uniform depolarizing noise $p$ and only $Z$ detectors (18{,}504
over 256 rounds). Each configuration uses the same 2{,}000 shots,
one BP run per shot, no memory or post-processing, and iteration
limits of 100 per window and 500 at final readout.

The conventional decoder restarts BP at each step, requires all
window checks to pass, and never reopens a commit. For each $W$,
we select its best $C$ by grid search. We count one update per active
edge per BP iteration over the shot, including retries. Counting
stops on abort, so early failures can lower the mean cost.

\begin{figure*}[t]
  \centering
  \includegraphics[width=\textwidth]{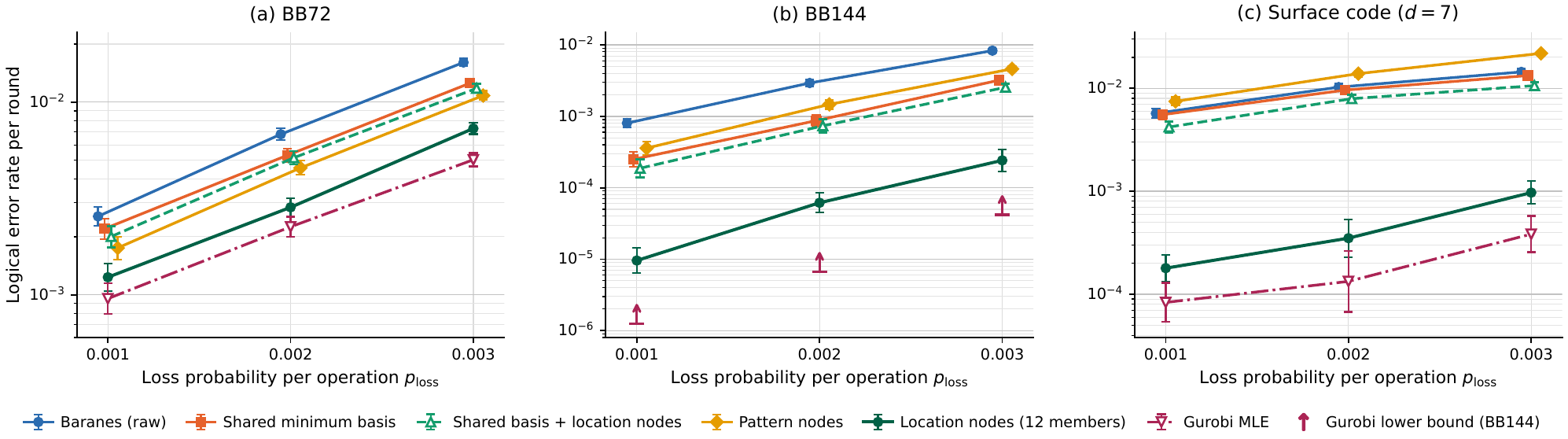}
  \caption{Per-round LER including unsolved shots (12 rounds, LDU each round, $\ppauli=0.001$).
  We offset single-run BP markers horizontally for clarity. Error bars show 95\% Wilson intervals.
  Gurobi covers all shots in (a,c) and only ensemble failures in (b), giving lower bounds (arrows).}
  \Description{Gurobi has fewer observed failures than the ensemble
  on BB72 and the surface code. On BB144, three unconnected arrows
  mark lower bounds on the Gurobi failure rate. The ensemble improves
  on single-run BP for all three codes.}
  \label{fig:e2}
\end{figure*}

Figure~\ref{fig:e1} varies $W$ at $p=0.003$. Table~\ref{tab:e1}
isolates each mechanism at $W=4$, $C=1$ for both noise rates.

\emph{Commit-region stopping} reduces failures from 236 to 109
at $p=0.002$ and from 1{,}117 to 736 at $p=0.003$, with 85--87\%
fewer edge updates. The conventional decoder proposed an invalid
commit only after reaching the iteration limit. In 60\% of these windows, the core
had passed all checks before oscillations in the buffer disturbed it.

\emph{Message inheritance} reduces edge updates by 24--30\%
at $W=4$ with little change in LER. In Figure~\ref{fig:e1}(b),
the two pairs of curves for this comparison nearly overlap.

\emph{Reopen} reduces failures by 33--55\% at $W=4$ while
increasing edge updates by 2--20\%. With one retry, we find no
significant gain from reopening two or three commits instead of
one (all paired $p\geq 0.21$).

\begin{table}[htbp]
  \caption{Failed shots out of 2{,}000 and mean edge updates per shot
  (in millions) on \BB{144} over 256 rounds. The first six rows
  fix $W=4$, so the buffer is $B=4-C$. The first four rows use
  $C=1$. The best conventional windows use $C=1$ with $W=24$ at
  $p=0.002$ and $W=8$ at $p=0.003$.}
  \label{tab:e1}
  \centering
  \small
  \begin{tabular*}{\columnwidth}{@{\extracolsep{\fill}}lrrrr@{}}
    \toprule
    & \multicolumn{2}{c}{$p=0.002$} & \multicolumn{2}{c}{$p=0.003$} \\
    Configuration & Failed & Updates & Failed & Updates \\
    \midrule
    Conventional window          & 236 & 38.1 & 1117 & 53.7 \\
    + commit-region stop         & 109 & 5.72 & 736  & 7.06 \\
    \quad + inheritance          & 113 & 3.99 & 742  & 5.20 \\
    \quad + reopen (1 retry)     & 49  & 5.85 & 496  & 8.22 \\
    \midrule
    TimeLeap ($C=1$, $B=3$)     & \textbf{52} & \textbf{4.11} & \textbf{492} & \textbf{6.22} \\
    TimeLeap ($C=2$, $B=2$)     & 134 & 3.09 & 868 & 5.55 \\
    \midrule
    Best conventional & 109 & 226.4 & 743 & 123.2 \\
    Whole graph, cold start      & 118 & --    & 750 & --    \\
    \bottomrule
  \end{tabular*}
\end{table}

TimeLeap's LER begins to level off at \mbox{$W=4$} for \mbox{$C=1$}. The conventional
decoder reaches the accuracy of cold-start whole-graph BP near
$W=8$. Compared with the best conventional window at each noise
rate, TimeLeap at \mbox{$W=4$}, $C=1$ reduces failures by 52\% and 34\%
at $p=0.002$ and $0.003$, respectively (paired $p\le 10^{-8}$),
and edge updates by 98.2\% and 95.0\%.

At fixed $W$, increasing $C$ leaves fewer rounds in the lookahead
buffer. Figure~\ref{fig:e1}(a) shows that the conventional decoder
has the fewest failures at $C=1$. For TimeLeap at $W=4$, increasing
$C$ from 1 to 2 saves 25\% of edge updates at $p=0.002$ and 11\%
at $p=0.003$, but raises the failure count by factors of 2.58 and
1.76, respectively (Table~\ref{tab:e1}). We therefore use $C=1$ for
the fixed-width comparisons below. When we vary $C$ in
Section~\ref{sec:res-latency}, we expand $W$ to preserve the buffer.

\subsection{Loss compilation}
\label{sec:res-compile}

In the atom-loss experiments, we prepare ideal encoded Bell pairs
between the $k$ logical qubits and $k$ noiseless reference qubits.
Each shot tests all $2k$ logical observables ($X$ and $Z$) jointly,
24 for each BB code and two for the surface code.

For the BB codes of Bravyi et al.~\cite{bravyi2024bb}, each SE round
prepares fresh ancillas, applies a 12-layer CX schedule (six $Z$-check
layers followed by six $X$-check layers, each realizing one monomial
of $A$ or $B$ as in a rigid ancilla-array shift), and measures the
ancillas. A teleportation LDU then loads a fresh data block, applies
$\mathrm{CX}(\text{old},\text{new})$, and measures the old block in
the $X$ basis while updating the Pauli frame. A noiseless stabilizer
and Bell-probe readout terminates the final round. For the $d=7$
rotated surface code ($[[49,1,7]]$), the same teleportation LDU
follows each four-layer SE round. Each stabilizer has weight six on
the BB codes (12 layers because $Z$ and $X$ checks run sequentially)
and weight of at most four on the surface code (four layers because $X$ and $Z$
checks run in parallel).

This schedule gives each physical atom a lifetime of one round.
Ancillas participate in the SE gates and are then measured. Data
atoms enter through one LDU and leave through the next. While present,
atoms undergo circuit-level depolarizing noise at rate $\ppauli$.
We apply two-qubit depolarizing noise after each CX, bit or phase flips
after resets and before readout, and single-qubit depolarizing noise
to atoms that idle during a layer.

Holding $W=4$ and $C=1$ fixed, we now vary how the decoder
represents loss. We test the four compilations of Section~\ref{sec:loss-graphs}
on 12-round circuits with an LDU every round, $\ppauli=0.001$, and
$\ploss\in\{0.001,0.002,0.003\}$. We sample the physical loss circuit
directly. Each point uses 10{,}000 shots for the BB codes
(20{,}000 for \BB{144} at $\ploss=0.001$) and 5{,}000 shots for the
$d=7$ rotated surface code.

Figure~\ref{fig:e2} compares all four compilations on the same GARI
graph. The single-run curves show how the basis and the encoding
of the loss time affect BP.

The \emph{shared minimum basis} beats raw hyperedges at every
point ($p\le 0.002$ on \BB{72} and $p\le 10^{-21}$ on \BB{144}).
\emph{Location nodes} further reduce failures at $\ploss=0.003$
(135 vs.\ 211 shots with differing outcomes and $p=5\times10^{-5}$ on \BB{144}, and
$p=0.005$ on \BB{72}) and at all three loss rates on the surface code
($p\le 10^{-9}$). At $\ploss=0.003$, the shared basis and location
nodes together reduce failures relative to raw hyperedges by 68\%
on \BB{144} and 25\% on \BB{72}. Edge updates fall by 55\% and
45\%, respectively.

\emph{Pattern nodes} perform best on \BB{72}, with about
20\% fewer logical errors than location nodes. They yield
$1.8$--$2.0\times$ as many failures on \BB{144} and perform worst
on the surface code, largely because BP fails to converge.

\subsection{Ensemble accuracy and comparison with MLE}
\label{sec:mle}

To improve convergence on the same graph, we run 12 BP members
with location nodes. We select the valid correction with the lowest
sum of marginal prior LLRs over flipped columns, breaking ties by
member index.

We tested three ways to diversify the search on the same 20{,}000
shots of the $d=7$ surface code (7 rounds, $\ppauli=\ploss=0.001$,
up to 100 iterations per attempt). Distinct fixed layer orders give 349 failures.
Adding disordered memory~\cite{muller2025relaybp} with
$\gamma_{m,v}\sim\mathcal U(0,0.4)$ reduces the count to 32. Reshuffling
the layers before each iteration brings it down to 23 (12 unsolved
and 11 logical).
Window MLE with $W=4$ fails 12 times and global MLE fails 10 times.

We retained the memory range from our earlier surface-code experiments.
For each BB code, we compared memory settings to reduce the number
of iterations while preserving accuracy.
On 4{,}000 six-round \BB{72} shots at $\ploss=0.001$, $\mathcal U(-0.2,0.2)$
took 16.3 iterations per member on average, compared with 20.4 for fixed
$\gamma_{m,v}=-0.1$, at similar accuracy.
For \BB{144}, after an initial screen on the first 2{,}000 of the
$\ploss=0.003$ shots in Figure~\ref{fig:e2}, we compared the leading
ranges on 20{,}000 shots with 12 rounds at $\ploss=0.002$. With
$\mathcal U(0,0.05)$, the ensemble averaged 43.6 iterations per member
and failed 16 times, versus 47.9 iterations and 17 failures without
memory.

For this short-block comparison, we chose 12 members because they
gave the fewest failures on all three samples. Ensembles of 1, 4, and 12
members failed 177, 39, and 23 times, respectively, on the surface
code, 44, 32, and 28 times on \BB{72}, and 111, 36, and 16 times
on \BB{144}.

In Figure~\ref{fig:e2}, we fix each code's memory range and allow
up to 100 iterations per attempt. Across the three loss rates, the ratio
of single-run to ensemble block failure rates with location nodes is
$1.6$--$1.8$ on \BB{72}, $10.4$--$19.6$ on \BB{144}, and
$10.4$--$23.0$ on the surface code (paired $p\le 10^{-9}$ on shared
shots). We use the GPU ensemble for the two lowest loss rates on
\BB{144}.

\paragraph{Comparison with MLE.}
Given the full syndrome, Gurobi~\cite{gurobi2026} searches for the
most likely combination of Pauli faults and one pattern per flagged
atom. Each pattern's probability sums over possible loss locations.

We run Gurobi on 30{,}000 shots each for \BB{72} and the surface
code (Table~\ref{tab:mle}). It proves optimality on all but 12 shots,
which time out on \BB{72} at $\ploss=0.003$.
The best feasible solutions at timeout yield four failures and
eight correct predictions. The ensemble fails $1.26$--$1.44$ times
as often as Gurobi on \BB{72} and $2.15$--$2.63$ times as often
on the surface code.

On \BB{144}, we run Gurobi only on the 89 ensemble failures.
Of 88 proven optima, 12 yield logical errors. The remaining shot
times out at $\ploss=0.003$ with a correct prediction. Using all
shots at each loss rate as the denominator gives the lower bounds
in Figure~\ref{fig:e2}(b). This sampling rule would miss 104 of
586 Gurobi failures on \BB{72} at $\ploss=0.003$.

\begin{figure*}[t]
  \centering
  \includegraphics[width=\textwidth]{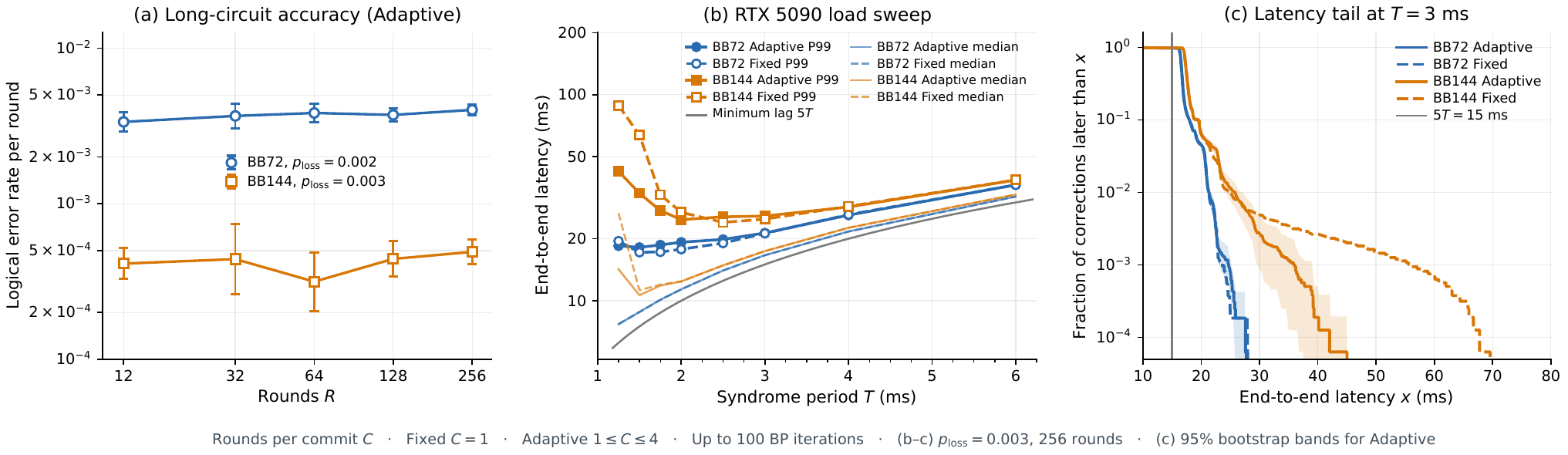}
  \caption{Real-time decoding on an RTX~5090 (16 members, shared commits, 100-iteration limit).
  (a) Adaptive per-round LER at $T=3$\,ms with transformed 95\% Wilson intervals.
  (b) Median (thin) and P99 (marked) latency versus $T$. (c) Latency tail at $T=3$\,ms.
  Panels (b,c) reuse 64 shots per code across policies and periods ($R=256$, $\ploss=0.003$).
  Shading shows pointwise 95\% bootstrap intervals for Adaptive,
  resampling shots. Gray lines mark the minimum structural lag ($5T$)
  for ordinary rounds with periodic inputs.}
  \Description{Per-round error rates vary little with circuit length.
  At short syndrome periods, batching queued rounds lowers BB144
  tail latency. At three milliseconds, the two policies have similar
  medians and 99th percentiles.}
  \label{fig:latency}
\end{figure*}

\begin{table}[htbp]
  \caption{Failed shots in Figure~\ref{fig:e2}. The last column counts
  Gurobi failures that 12-member BP decoded correctly. On \BB{144},
  testing only BP failures gives a lower bound on Gurobi's total
  and leaves this count unknown (---).}
  \label{tab:mle}
  \small
  \centering
  \begin{tabular*}{\columnwidth}{@{\extracolsep{\fill}}llrrrr@{}}
    \toprule
    & & & & \multicolumn{2}{c}{Gurobi failures} \\
    \cmidrule(l){5-6}
    Code & $\ploss$ & Shots & BP failures & Total & BP correct \\
    \midrule
    \BB{72}  & 0.001 & 10{,}000  & 147 & 114 & 24 \\
             & 0.002 & 10{,}000  & 336 & 267 & 58 \\
             & 0.003 & 10{,}000  & 841 & 586 & 104 \\
    \midrule
    \BB{144} & 0.001 & 200{,}000 & 23 & $\geq 3$ & --- \\
             & 0.002 & 50{,}000  & 37 & $\geq 4$ & --- \\
             & 0.003 & 10{,}000  & 29 & $\geq 5$ & --- \\
    \midrule
    Surface  & 0.001 & 20{,}000 & 43 & 20 & 2 \\
    $d=7$    & 0.002 & 5{,}000  & 21 & 8  & 1 \\
             & 0.003 & 5{,}000  & 58 & 23 & 6 \\
    \bottomrule
  \end{tabular*}
\end{table}

\subsection{Long circuits and real-time decoding}
\label{sec:res-latency}

The client needs one consistent stream of corrections as the
circuit runs. We therefore give all members the same shared committed
history (Section~\ref{sec:shared-commit}). With independent histories,
members that cannot find a valid commit drop out, so the ensemble
can shrink as the circuit grows longer. Shared commits keep every
member active. Even a member that fails on one window can adopt the
winner's decisions and participate in the next.

We note that this common history limits the diversity of solutions the ensemble
can explore. Synchronization also takes time. At each window the
server waits for all members and distributes the winner's decisions.
Members that disagree on any committed variable reset their BP
messages.

\paragraph{Long-circuit accuracy.}
Throughout Figure~\ref{fig:latency}, we use 16 members with shared
commits and $\ppauli=0.001$. In panel~(a), we run Adaptive at
$T=3$\,ms for
12, 32, 64, 128, and 256 rounds. Each point uses 1{,}000 shots except
at $R=12$ (5{,}000 for \BB{72}, 15{,}000 for \BB{144}).
The per-round failure rates in Figure~\ref{fig:latency}(a) are
consistent with a roughly constant rate over these lengths.
We fit $-\ln(1-P_R)=a-R\ln(1-p_r)$ by inverse-variance weighting.
The fitted rates per round (with one standard error) are
\mbox{$(3.93\pm0.12)\times10^{-3}$} for \BB{72} at $\ploss=0.002$
and \mbox{$(4.48\pm0.35)\times10^{-4}$} for \BB{144} at $\ploss=0.003$.

\paragraph{End-to-end latency.}
The client and decoder communicate over a Unix domain socket on one
Linux host (AMD Ryzen~7 9850X3D, NVIDIA RTX~5090).
We replay the same 64 shots of 256 rounds per code at eight syndrome
periods, interleaving the two policies within each shot. We set
$\ploss=0.003$ for both codes to stress the service. At this higher
loss rate on \BB{72}, 58 of the 64 shots fail under Adaptive at
$T=3$\,ms. Panels (b,c) of Figure~\ref{fig:latency} include every
returned correction, including those sent before a failure and at
final readout. We exclude failure notifications.

At $T=3$\,ms, Adaptive commits multiple rounds in only 0.6\% of
windows on \BB{72} and 2.2\% on \BB{144}. Median end-to-end latency
is 16.6 and 17.4\,ms, respectively. The corresponding median
post-release latencies for ordinary rounds are 1.6 and 2.4\,ms.
On both codes, the medians for the first and last 64 rounds
differ by less than 0.2\,ms.
On \BB{72}, P99 is 21.2\,ms under Fixed and 21.3\,ms under Adaptive,
with no correction exceeding 28\,ms.
On \BB{144}, P99 is 24.9\,ms under Fixed and 25.8\,ms under Adaptive,
while Adaptive cuts P99.9 from 55.6 to 35.9\,ms and the maximum
latency from 69.6 to 45.0\,ms.
Only four shots under Fixed and two under Adaptive contribute
corrections above 40\,ms, so the extreme tail in
Figure~\ref{fig:latency}(c) is sensitive to individual shots.

\paragraph{Load sweep and adaptive batching.}
As $T$ decreases from right to left in Figure~\ref{fig:latency}(b),
the minimum structural lag (gray line) falls, but the GPU has less
time to process each round. On \BB{72}, median latency stays close
to $5T$ throughout the sweep. On \BB{144}, P99 latency under Fixed
rises sharply below $T=2$\,ms. At $T=1.25$\,ms, the backlog grows
over the shot. From the first to the last 64 rounds,
median latency rises from 14.2 to 39.8\,ms under Fixed and from
13.3 to 14.9\,ms under Adaptive.

At this load, Adaptive commits multiple rounds in 83\% of windows
(Table~\ref{tab:adaptive}). Batching reduces repeated work enough
to offset the extra structural lag and cut P99 from 88.6 to
42.5\,ms. On the 15{,}558 corrections matched by shot and round,
P99 falls by 49.5\,ms. With 11 failures under Fixed and 9 under
Adaptive, the 64 shots do not resolve a difference in error rates.

\begin{table}[htbp]
  \caption{Multi-round windows under Adaptive and P99
  change (Adaptive minus Fixed) on \BB{144} in Figure~\ref{fig:latency}(b).
  Intervals use 4{,}000 paired bootstrap samples of 64 shots.}
  \label{tab:adaptive}
  \centering
  \small
  \begin{tabular*}{\columnwidth}{@{\extracolsep{\fill}}lrrr@{}}
    \toprule
    $T$ (ms) & $C>1$ (\%) & $\Delta$P99 (ms) & 95\% interval \\
    \midrule
    1.25 & 83.41 & $-46.12$ & $[-64.56,-22.55]$ \\
    1.50 & 23.35 & $-30.49$ & $[-40.86,2.75]$ \\
    1.75 & 10.71 & $-5.28$  & $[-33.01,5.53]$ \\
    2.00 &  6.65 & $-2.12$  & $[-25.22,2.93]$ \\
    2.50 &  3.30 & $+1.53$  & $[-8.17,3.33]$ \\
    3.00 &  2.20 & $+0.88$  & $[-3.69,2.23]$ \\
    4.00 &  0.40 & $-0.20$  & $[-2.06,-0.07]$ \\
    6.00 &  0.03 & $-0.07$  & $[-0.20,0.07]$ \\
    \bottomrule
  \end{tabular*}
\end{table}

\section{Discussion}
\label{sec:discussion}

Reopening appears most helpful when nonconvergence dominates.
We repeated Section~\ref{sec:res-stream} with inheritance at
$p=0.002$, $W=4$, $C=1$ (2{,}000 shots per code). On \BB{90},
215 of 216 failures were unsolved, and one retry cut failures
by 30\% to 151. On \BB{72}, 103 of 342 failures were unsolved,
and one retry cut failures by 12\% to 301.

\paragraph{Hardware scaling.}
A faster GPU could shorten BP service time and sustain shorter
syndrome periods. An FPGA implementation of BP~\cite{maurer2025fpga}
could also pipeline check updates and reduce launch overhead.
At a given $T$, either approach could reduce post-release latency,
but the window schedule still requires five subsequent rounds
before an ordinary correction can be released.

\paragraph{Limitations and open directions.}
Four architectural and algorithmic trade-offs remain. First, our
simulations run a teleportation LDU every round, which keeps each
atom's lifetime within one round. At lower loss rates, less frequent
LDUs may be preferable to reduce physical overhead and would also
produce fewer loss readout flags on average, though each flag would
carry more candidate locations and require a larger lookahead buffer.
How BP converges under that trade-off remains to be tested.

Second, shared commits require all members to synchronize at every
window boundary. Waiting for the slowest member exposes tail latency
to stragglers, and under heavy load expanding the core ($C\leq4$)
forces BP to close all $C$ rounds together, which is harder than
single-round commits when difficult clusters arrive. Quorum-based
early stopping and partial commits that accept a valid prefix of a
failed batch could decouple throughput from worst-case convergence.

Third, our evaluation targets quantum memory with a fixed buffer and
one-round reopen. Broader fault-tolerant circuits may require
adapting the buffer size dynamically and restricting where reopening
is permitted. In particular, non-Clifford feed-forward measurements
impose hard commit boundaries that forbid revising earlier decisions.
On \BB{144}, where nonconvergence causes 70\% of failures at $R=256$
in Figure~\ref{fig:latency}(a) (versus under 1\% on \BB{72}), adding
a localized fallback for unsolved windows without delaying subsequent
windows is another open challenge.

Fourth, all loss compilations evaluated here assume independent
single-atom losses, matching isolated gate losses but only
approximating correlated losses such as joint AOD transport failures.
Capturing multi-atom correlations on a fixed graph without
exponential state growth, and replacing offline per-code memory
tuning with adaptive schedules, remain open.

\paragraph{Other platforms.} Delayed erasures also occur outside neutral
atoms. Dual-rail cavity experiments detect erasures at
readout~\cite{chou2024dualrail}. Kang et al.~\cite{kang2023metastable}
propose erasure checks for metastable ions. Each platform requires
a model of the errors induced before detection. For example, a
leaked transmon can still impart conditional phases to other
qubits~\cite{varbanov2020leakage}, so the skipped-gate model of
Section~\ref{sec:model} need not apply.
We leave such extensions to future work.

\section{Related Work}
\label{sec:related}

\paragraph{Windowed and streaming QEC decoding.}
Sliding-window decoders for qLDPC codes combine BP with
ordered-statistics decoding~\cite{huang2023window} or guided
decimation~\cite{gong2024lowlatency}. Kuo and Lai~\cite{kuo2024streaming}
adapt the window shift in mixed-alphabet BP. Maurer et
al.~\cite{maurer2025fpga} implement windowed
Relay-BP~\cite{muller2025relaybp} on FPGAs for the gross code.
Other approaches use BP-guided beam search~\cite{ye2025beam}
or prune the search over fault sets~\cite{beni2025tesseract}.

\paragraph{Latency-aware decoding.}
Parallel windows raise throughput~\cite{skoric2023parallel,tan2023parallel},
but one window may still have to wait for its neighbor.
SWIPER~\cite{viszlai2025swiper} predicts these dependencies to
reduce reaction time in lattice surgery. Chen et al.~\cite{qecstack2026}
run two decoders speculatively.

ADaPT~\cite{oberoi2026adapt} expands low-confidence windows and
tunes its threshold to control the retry rate.
Mishima et al.~\cite{mishima2026gap} use a spatiotemporal
complementary gap to decide when to enlarge the buffer.
Decoder switching~\cite{toshio2025switching} sends uncertain windows
to a stronger decoder. TimeLeap uses the number of queued rounds
to choose the core size while keeping the lookahead fixed.
If no candidate satisfies the retiring checks, it reopens the last
committed round.

\paragraph{Classical SC-LDPC windowed decoding.}
Message inheritance draws on pipeline~\cite{feltstrom1999ldpccc}
and windowed decoding~\cite{iyengar2012windowed,sc2026survey} of
spatially coupled LDPC codes. Classical decoders limit error
propagation before committing through adaptive
shifts~\cite{klaiber2018adaptive}, window expansion, or variable-node
doping~\cite{zhu2020propagation}.

\paragraph{Atom-loss decoding.}
For delayed erasures in neutral-atom qLDPC
circuits~\cite{xu2024neutral,losstolerant2026arch}, Baranes et
al.~\cite{baranes2025loss} average loss hyperedges across locations
without enforcing exclusivity. Liu et al.~\cite{liu2026envelope}
enforce one loss per atom in Envelope-MLE. Our pattern nodes
encode this model. BP converges more often when location nodes
and shared Pauli variables represent the same factor. We compile
these variables into a fixed GPU graph and simplify it with
GARI~\cite{gari2025}. Related work studies correlated atom
loss~\cite{perrin2026loss} and mixture decoding for gate-partner
losses~\cite{mixture2026loss}.

\section{Conclusion}
\label{sec:conclusion}

TimeLeap handles delayed atom loss on a fixed decoding graph by
sharing gauge variables across candidate loss times and activating
one location node per flagged atom. Each BP member stops when the
commit region is consistent. Members that agree with the shared
commit reuse messages on overlapping rounds. If no member can
satisfy the retiring checks, the ensemble reopens the last committed
round and retries once. Under load, the members can jointly commit
up to four queued rounds at a time.

On the 256-round Pauli-only \BB{144} benchmark, TimeLeap with a
four-round window reduces failures by 34--52\% and edge updates by
95--98\% relative to the best conventional sliding window tested. At
$\ploss=0.003$, shared-basis location nodes reduce failures by 68\%
on \BB{144} and 25\% on \BB{72} relative to raw hyperedges, while
cutting edge updates roughly in half. At $T=3$\,ms on an RTX~5090,
median end-to-end latency is 16.6\,ms on \BB{72} and 17.4\,ms on
\BB{144}. At $T=1.25$\,ms, adaptive core sizing cuts \BB{144} P99
latency by 52\%, from 88.6 to 42.5\,ms. These results show that
message inheritance and revocable commits let a single GPU decode
delayed atom loss with three rounds of lookahead while keeping pace
with a 3\,ms syndrome period on both codes.

\bibliographystyle{ACM-Reference-Format}
\begingroup
\interlinepenalty=10000
\bibliography{refs}
\endgroup

\section*{AI Use Disclosure}
We used ChatGPT (OpenAI), Gemini (Google), and Claude
(Anthropic) to help develop and debug decoder implementations, design
ablation experiments, and prepare experimental scripts. We also used
these tools to investigate loss-model equivalence, analyze decoder
convergence and latency, and generate plotting scripts and figures
from experimental data. The
authors reviewed the implementations, verified the experimental results,
and take responsibility for the methodology, interpretation, and
conclusions of this work.

\ifdefined\IncludeDetails
  \clearpage
  \appendix
  \IncludeDetails
\fi

\end{document}